\documentclass{article}

\usepackage{arxiv}

\usepackage[utf8]{inputenc}
\usepackage[T1]{fontenc}
\usepackage{hyperref}       
\usepackage{url} 
\usepackage{booktabs}       
\usepackage{amsfonts}       
\usepackage{nicefrac}       
\usepackage{microtype}    
\usepackage{graphicx}
\usepackage{doi}
\usepackage{tcolorbox}

\usepackage[style=numeric, doi=true, url=false, backend=biber]{biblatex}
\title{Consistency-Aware Platform-Oriented Development of Variant-Rich Multi-Domain Systems}

\author{ \href{https://orcid.org/0009-0007-0173-5964}{\includegraphics[scale=0.06]{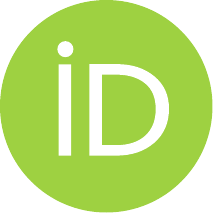}\hspace{1mm}Simon Bothe} \\
	Karlsruhe Institute of Technology \\
	\texttt{simon.bothe@kit.edu} \\
	\And
	\href{https://orcid.org/0000-0001-7652-6525}{\includegraphics[scale=0.06]{logo/orcid.pdf}\hspace{1mm}Tobias Pett} \\
	Karlsruhe Institute of Technology \\
	\texttt{tobias.pett@kit.edu} \\
    	\And
	\href{https://orcid.org/0000-0002-7153-761X}{\includegraphics[scale=0.06]{logo/orcid.pdf}\hspace{1mm}Ina Schaefer} \\
	Karlsruhe Institute of Technology \\
	\texttt{ina.schaefer@kit.edu} \\
}

\hypersetup{
pdftitle={Consistency-Aware Platform-Oriented Development of Variant-Rich Multi-Domain Systems},
pdfsubject={cs.SE},
pdfauthor={Simon Bothe, Tobias Pett, Ina Schaefer},
pdfkeywords={Platform-Oriented Development, View-Based Development, Multi-Domain Variability, Consistency Preservation},
}

\begin{document}
\maketitle

\begin{abstract}
Cyber-physical systems consist of models from different domains, such as electrical, mechanical, and software engineering. 
Keeping consistency between system models of different domains is required in order to design a valid product.
In addition to consisting of multiple domains, cyber-physical systems exist in a variety of variants to satisfy individual customer needs and requirements.
Modern consistency preservation approaches can preserve consistency between system domain models and have been applied to variant-rich multi-domain systems with success.
A variant-rich system can either be developed via product-oriented development or via platform-oriented development, but currently no approach for consistency-aware platform-oriented development of variant-rich multi-domain systems exists.
We introduce a development process to support platform-oriented development on variant-rich multi-domain systems.
This development process integrates with existing consistency preservation approaches to ensure consistency between system domains.
The developer applies changes to a view of a single-domain variability model and propagates the changes back to the original model.
This change propagation triggers the consistency preservation and ensures consistency between all variability models of different domains.
Through an evaluation of the development process, we show the soundness of this approach and present average runtimes of individual process steps to discuss the applicability in practice.
\end{abstract}


\begin{tcolorbox}[colback=gray!8,colframe=gray!40, arc=2pt, boxrule=0.5pt,left=6pt, right=6pt, top=4pt, bottom=4pt]
\small
\textbf{Disclaimer}\\
This preprint presents work that has been submitted to the 23th European Conference on Modelling Foundations and Applications (ECMFA) for peer review. \\

Please note that the manuscript may undergo further revisions before final publication.\\
The current version is dated December 7, 2026. \\
\textit{This preprint is shared under the terms of arXiv’s default license}
\end{tcolorbox}

\section{Introduction}\label{ch:introduction}
The development of modern cyber-physical systems includes heterogeneous models that model different domains of the system~\cite{pretschnerSoftwareEngineeringAutomotive2007}.
These models are called \textit{domain models}.
Each domain model separates concerns by modeling the system from the view of different fields of interest or knowledge~\cite{brambillaModelDrivenSoftwareEngineering2017}.
Domain models of different domains can include semantic overlaps, because they describe the same system.
If semantically overlapping information is different between domain models, the resulting ambiguity is called an \textit{inconsistency}.
To avoid inconsistencies between domain models, information changes in one domain model must always be followed by changes of semantically overlapping information in all other domain models.
The Vitruvius approach~\cite{klare_enabling_2021} allows the definition of a \textit{Virtual Single Underlying Model} (V-SUM) to fulfill this need.
A V-SUM includes unidirectional \textit{Consistency Preservation Rules} (CPRs), which are triggered when predefined changes are applied and synchronize the semantic overlap between domain models by propagating \textit{consequential changes} to subsequent domain models.
To apply changes to a V-SUM, Vitruvius supports view-based development~\cite{atkinson_orthographic_2010} by projecting domain models to \textit{views}.
A view is a representation of specific information from one or multiple domain models tailored to fulfill a stakeholder's need.
Changes to these views are required to be propagated back into the domain model(s) they originate from, to apply the changes to a domain and trigger CPRs to preserve consistency.

\begin{figure}[t]
\centering
\includegraphics[width=0.6\linewidth]{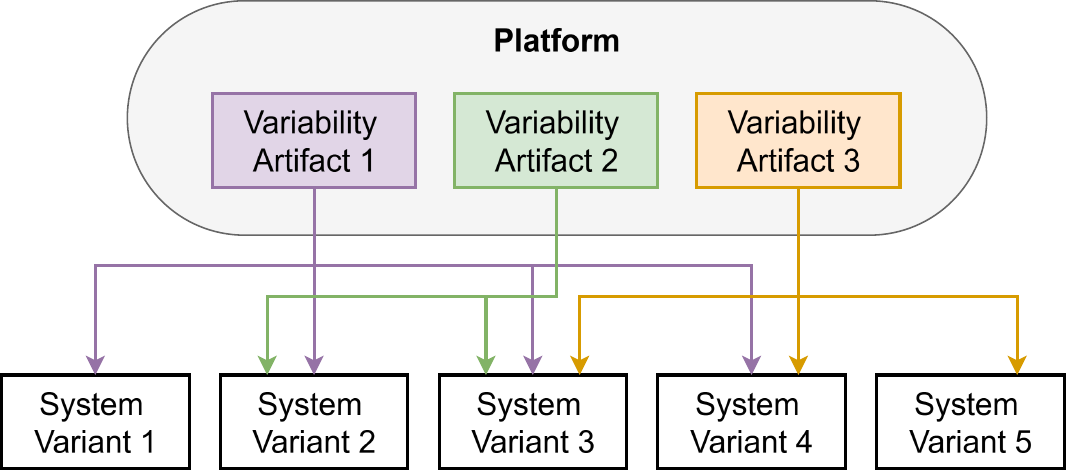}
\caption{A platform to implement a variant-rich system. The variability artifacts include configuration information to derive system variants (e.g., variability artifact 2 is used to derive system variants 2 and 3).}\label{fig:platform}
\end{figure}

Modern cyber-physical systems exist in a variety of variants, to satisfy individual customer needs and requirements (e.g. cars).
All these variants share a common core functionality, but differentiate themselves depending on individual customer needs and requirements.
Such a variant-rich system can either be implemented by cloning and editing individual variants, or by building a \textit{platform}~\cite{mahmood_seamless_2021}~\cite{mahmood_virtual_2024}.
The platform includes artifacts that represent system configuration information and can be combined to derive possible system variants.
An example platform for a system with five variants can be seen in Figure~\ref{fig:platform}.
The depicted variability artifacts are applied (in combination) to derive system variants one to five.
Instead of developing individual system variants, the development for a variant-rich system can happen entirely through development of variability artifacts in the platform.
This paradigm for variant-rich system development is called \textit{platform-oriented development}.

If a cyber-physical system includes multiple variants with multiple domains, we call it a \textit{multi-domain variant-rich system}.
In these cases, variability artifacts as depicted in Figure~\ref{fig:platform} exist for each domain.
The Vitruvius approach is also applicable to multi-domain variant-rich systems via the \textit{Var-V-SUM}, by using platform models as domain models and preserving consistency between variability artifacts~\cite{bothe_lifting_2026}.
% Development SOTA
The state-of-the-art for view-based development on a Var-V-SUM consists of projecting individual system variants into views by applying variability artifacts from the domain models~\cite{ananievaConsistentViewBasedManagement2022}.
Changes on the system variants are then propagated back by calculating the change impact on the variability artifacts in the domain models.
This development paradigm is sufficient for changes that affect a few system variants, but is limited for changes that affect an extensive amount of system variants.
These changes can be performed via platform-oriented development, but platform-oriented development is currently not supported in the Var-V-SUM.

We enable the platform-oriented development of variant-rich multi-domain systems by proposing a development process that applies view-based development to multi-domain platforms together with consistency preservation between domains.
We employ \textit{delta-oriented variability modeling}~\cite{schaeferDeltaOrientedProgrammingSoftware2010} and \textit{Vitruvius}~\cite{klare_enabling_2021} to apply the development process to the Var-V-SUM and evaluate it for platform evolution.
The results show the development process generates views on variability artifacts to allow for platform-oriented development, propagates changes on these views back into the domain models, and triggers consistency preservation.
Runtime measurements show that the change propagation is lightweight and has no significant impact on tool runtimes.
\newpage
\section{Background}\label{ch:background}

\paragraph{Delta-Oriented Variability Modeling:}
Cyber-physical systems exist in multiple variants.
Developing one system clone per variant leads to redundancies between variants, which complicates the development.
\textit{Delta-oriented variability modeling}~\cite{schaeferDeltaOrientedProgrammingSoftware2010}~\cite{clarkeAbstractDeltaModelling2015} is a transformational approach to model variant-rich systems while avoiding redundancies.
Changes to existing models are explicitly modeled as \textit{delta operations} and bundled in \textit{deltas}.
Collections of deltas are called a \textit{delta repository}.
A source system variant can be transformed into a target system variant by applying one or multiple deltas, which apply all delta operations contained in them to the source variant.
Consequently, every system variant can be described as a set of deltas, which derive that exact system variant when all of them are applied.
Since deltas and delta operations fundamentally only describe changes, they can also be used to describe system evolution~\cite{nahrendorf_applying_2018}, in addition to modeling system variants.
Such system evolution deltas can be used to describe changes of system variant deltas.
These deltas of deltas are called \textit{higher-order deltas}~\cite{lityHigherorderDeltaModeling2016}.

Delta-oriented variability modeling can be instantiated with the \textit{generic delta metamodel}.
The generic delta metamodel describes the structure of a delta and delta operations that are necessary to generically describe changes on models.
To use delta-oriented variability modeling in practice, tools generate domain-specific delta metamodels, called \textit{delta dialects} (e.g. with \textit{DeltaEcore}~\cite{seidlDeltaEcoreaModelbasedDelta2014}).
Instances of delta dialects include deltas and delta operations, describing changes in that specific domain.

\begin{figure}[ht]
\centering
\includegraphics[width=0.8\linewidth]{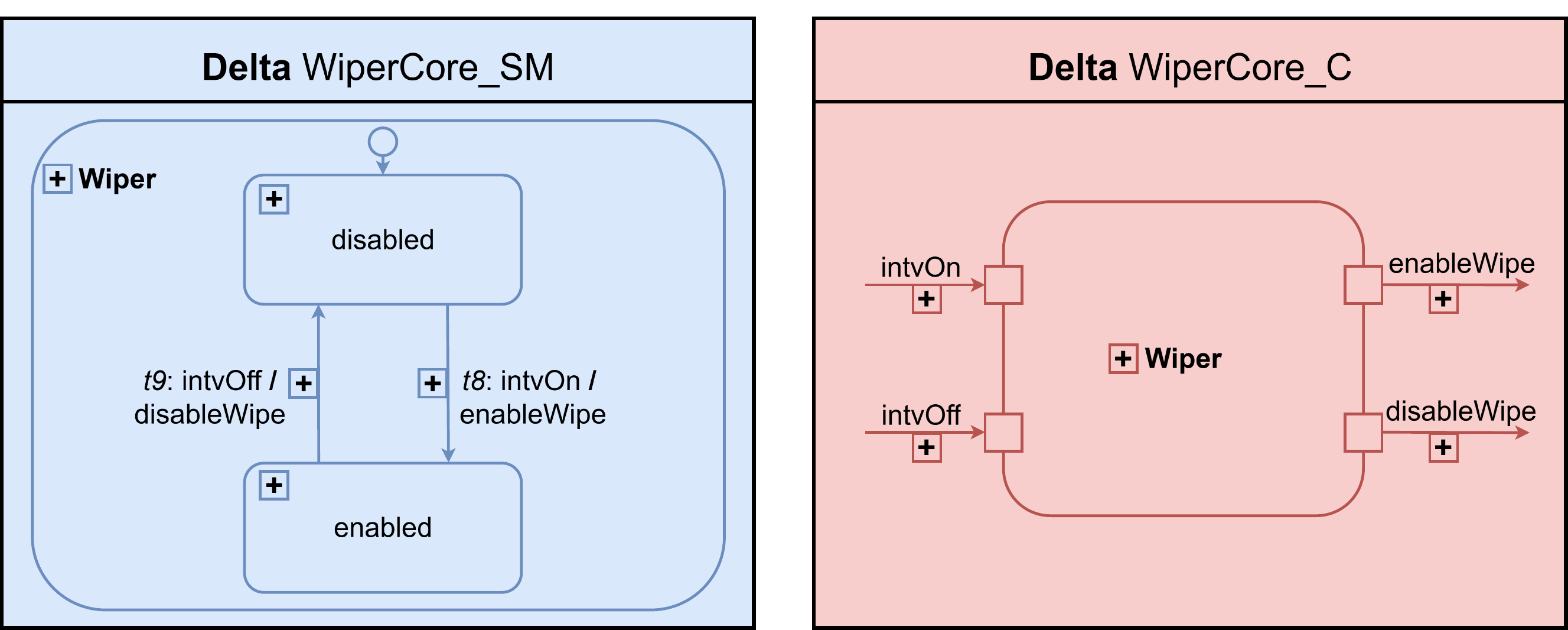}
\caption{A BCS statemachine delta on the left and a BCS component delta on the right. The \fbox{\textbf{+}} boxes mark the additions for a delta application.}\label{fig:example_delta}
\end{figure}

\begin{figure}[ht]
\centering
\includegraphics[width=0.9\linewidth]{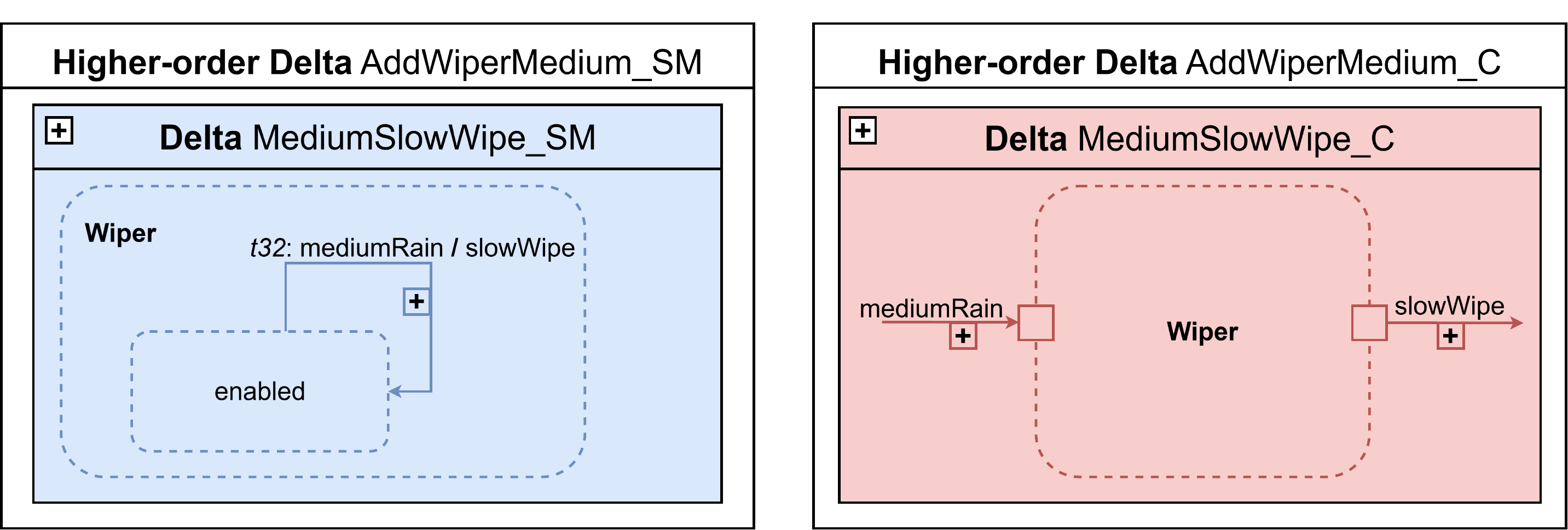}
\caption{A BCS statemachine higher-order delta on the left and a BCS component higher-order delta on the right. Applying them adds new deltas that can be applied to modify the statemachine and component added by the deltas depicted in Figure~\ref{fig:example_delta}.}\label{fig:example_hodelta}
\end{figure}

\paragraph{Running Example - The Body Comfort System}
We use the \textit{Body Comfort System} (BCS)~\cite{lityDeltaorientedSoftwareProduct2017} as a running example for the remainder of this work.
The BCS models Electronic Control Units (ECUs) in a car.
These ECUs are modeled with domain models of two different domains: The component domain and the statemachine domain.
The component domain is a structural view on an ECU with components, ports with signals, and connectors between ports.
The statemachine domain is a behavioral view on an ECU with statemachines, states, and transitions between them with signals as transition triggers/effects.
Figure~\ref{fig:example_delta} depicts a delta for the statemachine domain on the left side, and a delta for the component domain on the right side.
These deltas can be applied to derive a system variant that includes the ECU for the wiper system.
The statemachine delta adds a statemachine to describe the behavior of the wiper ECU with two states and two transitions.
Each transition is triggered by a received signal and sends a signal as the transition effect.
To be able to send and receive signals, the ECU is required to have physical ports for these signals in the component domain.
The component delta adds the wiper component, with two input and output ports for each required signal.
Together, these deltas represent the addition of the wiper ECU.
As part of the BCS evolution scenarios~\cite{nahrendorf_applying_2018}, the wiper ECU is evolved.
A new variant allows to activate the wipers at reduced speed if a rain sensor detects a medium intensity of rain.
Higher-order deltas can describe such an evolution of deltas.
Figure~\ref{fig:example_hodelta} depicts higher-order deltas to evolve the wiper ECU for both the statemachine domain on the left side and the component domain on the right side.
The statemachine higher-order delta adds a new applicable delta that adds a new transition with trigger and effect signals to the wiper statemachine when applied.
The component higher-order delta adds a new applicable delta that adds an input and an output port for these two signals to the wiper component when applied.
If both added deltas are applied to derive a system variant, the wiper ECU of this system variant has the new functionality.
This evolution represents platform-oriented development, because it adds variability artifacts in the form of deltas to the domains.

\begin{figure}[ht]
\centering
\includegraphics[width=0.68\linewidth]{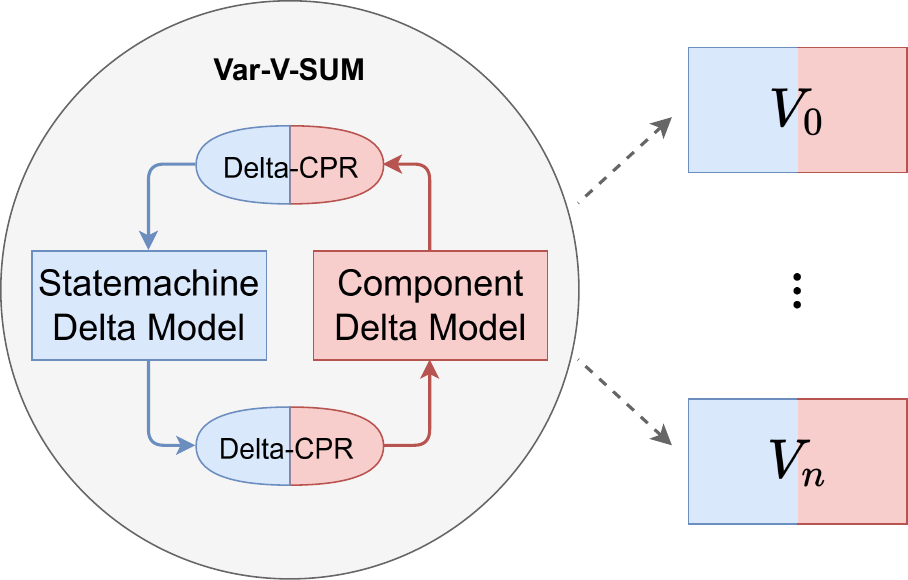}
\caption{The Var-V-SUM for the BCS, containing the statemachine delta domain model and component delta domain model. 
Both the statemachine and component domain models of all BCS variants $V_0$ to $V_n$ can be derived from the delta domain models.
The Delta-CPRs between the delta domain models ensure the two domain models of derivable BCS variants are consistent with each other.}\label{fig:var-v-sum}
\end{figure}

\paragraph{Extending the V-SUM with Deltas:}
Delta-oriented variability modeling with delta dialects can be combined with the Vitruvius approach to create the \textit{Var-V-SUM}~\cite{bothe_lifting_2026}.
The Var-V-SUM is a Vitruvius V-SUM with delta dialect instances as the domain models (\textit{delta domain models}).
Since their domain models are deltas, the CPRs between them are adjusted accordingly to create \textit{Delta-CPRs}.
The Delta-CPRs ensure automatic management of semantic overlap of delta domain models, to guarantee only consistent system variants can be derived from them.
The application of the higher-order delta depicted on the left side of Figure~\ref{fig:example_hodelta} triggers Delta-CPRs in our running example.
The Delta-CPRs apply the higher-order delta depicted on the right side of Figure~\ref{fig:example_hodelta} as a consequential change.
This ensures all derivable system variants that include the wiper statemachine extension also include the wiper component extension to send and receive the signals needed for the new statemachine trigger and effect.
Figure~\ref{fig:var-v-sum} depicts the Var-V-SUM for the BCS~\cite{bothe_lifting_2026}.
The statemachine delta domain model and component delta domain model include deltas for the derivation of a statemachine domain model and component domain model, respectively.
The Delta-CPRs at the top of the depicted Var-V-SUM ensure changes in the component delta domain model are followed by consequential changes in the statemachine delta model.
The Delta-CPRs at the bottom of the depicted Var-V-SUM serve the same purpose, but with opposite delta domain models as shown in the example.
Delta-CPRs in both directions ensure the domain models of all derivable BCS variants $V_0$ to $V_n$ are consistent, because semantic overlaps are already addressed in the delta domain models by Delta-CPRs.
\section{Platform-Oriented Development Process}\label{ch:process}
\begin{figure}[ht]
\centering
\includegraphics[width=\linewidth]{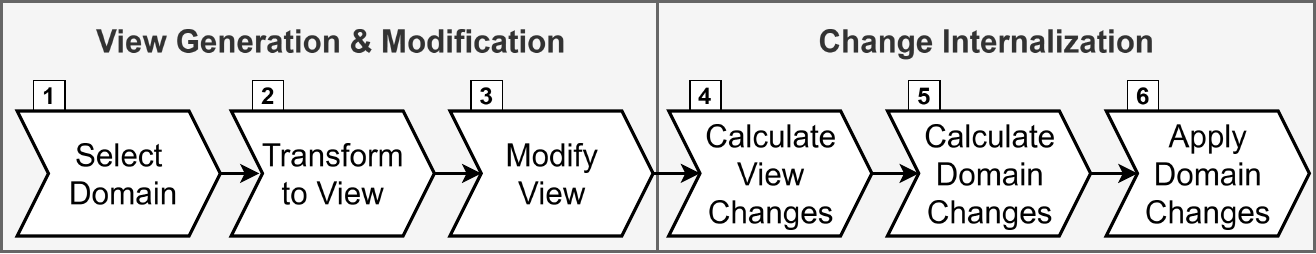}
\caption{A visualization of the proposed development process to apply view-based development to multi-domain platforms with delta domain models. The development process consists of two high-level steps: \texttt{View Generation \& Modification} and \texttt{Change Internalization}. Each high-level step can be divided into low-level steps.}\label{fig:process}
\end{figure}
Delta-oriented variability modeling natively supports platform-oriented development, because changes on a delta concern all variants, derivable from the application of that delta.
We present a development process to realize platform-oriented development on multi-domain platforms with delta domain models (such as the Var-V-SUM) that integrates with existing consistency preservation.
The development process consists of six process steps depicted in Figure~\ref{fig:process}.
It starts with the generation of a view, representing a previously selected delta domain model.
The developer is then able to modify the created view and propagate changes of this view back in the original delta domain model.
This last step of propagating changes from views to the delta domain model is called \textit{change internalization}~\cite{ananievaConsistentViewBasedManagement2022}.
We provide an abstract description of each development process step and assign them process step numbers \fbox{1} to \fbox{6}, corresponding to the execution order.

\paragraph{\fbox{1} Domain Selection}
As the first step to simplify the multi-domain platform, a developer selects which delta domain model concerns them.
The generated view will only include information from, and changes will only be propagated into, that selected delta domain model.

\paragraph{\fbox{2} View Transformation}
The developer starts the transformation of the selected delta domain model into a view by executing a model transformation.
The resulting view includes only deltas and delta operations that are included in the selected delta domain model.
We call this generated view a \textit{delta view}, since it represents a view on a delta domain model.

\paragraph{\fbox{3} View Modifications}
After a delta view is generated, the developer can add, remove, or change deltas and delta operations contained in it.
Since the developer works directly on variability artifacts in the form of deltas, this process step realizes platform-oriented development.
When the developer finishes the evolution of deltas and delta operations, they can commit the changes by starting the change internalization with the next step.

\paragraph{\fbox{4} View Change Calculation}
The developer starts the change internalization by generating a higher-order delta that represents the changes performed on the generated delta view.
Since the delta view includes deltas and delta operations, this newly created delta is a higher-order delta and describes evolution, rather than variation.
The resulting higher-order delta can be applied to the unmodified delta view constructed by the view generation to reconstruct the modified delta view.
We call the created evolution higher-order delta a \textit{higher-order view delta}.

\paragraph{\fbox{5} Domain Change Calculation}
The generated higher-order view delta describes changes on a generated delta view.
This delta view is not required to have the same structure as the delta domain model it was generated from and depends on the model transformation in the second step.
If the delta view and the delta domain model are structured differently, the higher-order view delta is not applicable to the delta domain model.
An additional transformation is required to obtain a higher-order delta that includes the delta view changes, but can also be applied to the delta domain model.
We call this transformed higher-order delta a \textit{higher-order propagation delta}.
The transformation to obtain a higher-order propagation delta depends on the structural differences between the delta view and the delta domain model.
If the higher-order view delta is already applicable to the selected delta domain model, the higher-order view delta is identical to the higher-order propagation delta, and a transformation consists of copying higher-order deltas and higher-order delta operations from the higher-order view delta to the higher-order propagation delta.

\paragraph{\fbox{6} Domain Change Application}
The developer applies the higher-order propagation delta to the selected delta domain model of the first step.
This application is always possible, because the previous transformation from higher-order view delta to higher-order propagation delta created a higher-order propagation delta specifically for that delta domain model.
The application of the higher-order propagation delta modifies deltas in the delta domain model.
As a consequence, this process step triggers the consistency preservation mechanisms.
\section{Technical Realization}\label{ch:process_real}
\begin{figure}[ht]
\centering
\includegraphics[width=0.9\linewidth]{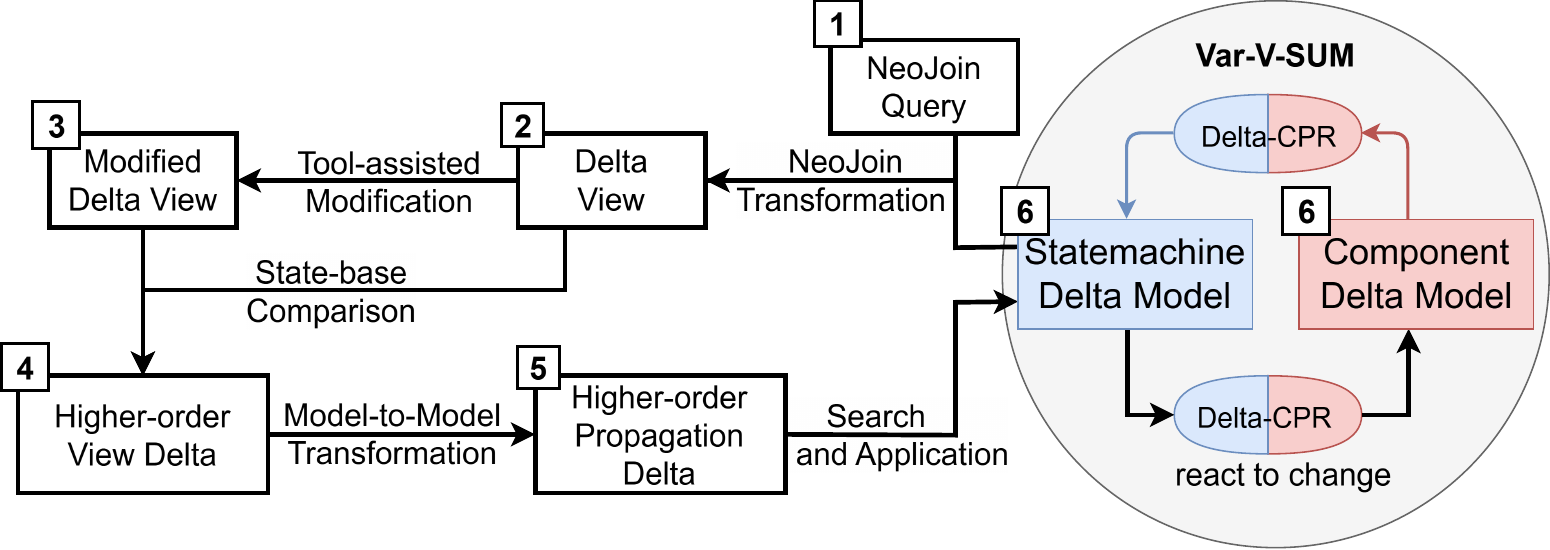}
\caption{The involved artifacts for the development process application to the BCS Var-V-SUM. Each artifact is labeled with a number that indicates which process step produced it. The higher-order view delta and higher-order propagation delta can be used to facilitate change traceability and change impact communication.}\label{fig:overview}
\end{figure}

The BCS Var-V-SUM depicted in Figure~\ref{fig:var-v-sum} represents a platform as introduced in Section~\ref{ch:introduction}, with multiple domains, a consistency preservation mechanism, and deltas as the variability artifacts.
This existing Var-V-SUM approach can be extended with the proposed development process of Section~\ref{ch:process} to enable platform-oriented development on delta views.
Figure~\ref{fig:overview} depicts the involved artifacts for the development process application to the BCS Var-V-SUM.
Each artifact is annotated with a number \fbox{1} to \fbox{6} to show which process step creates or modifies this artifact.
The remainder of this section explains the technical realization of the development process application to the Var-V-SUM and how these depicted artifacts are involved.
We illustrate the technical realization with the evolution scenario of the BCS running example from Section~\ref{ch:background}.

\subsection{View Generation \& Modification with the Var-V-SUM}\label{ch:process_real:sec:view}
\paragraph{\fbox{1} Selection via NeoJoin Queries}
The state-of-the-art view generation for Vitruvius is \textit{NeoJoin}~\cite{konig_dynamic_2025}~\cite{koniglars_language_2026}, a transformation framework for view generation.
NeoJoin can generate delta views from delta domain models via \textit{model-to-model transformations}~\cite{czarnecki2003classification}.
To execute these transformations, NeoJoin requires the definition of queries, which explicitly describe the transformation from a domain model to a view.
For our development process realization, we apply NeoJoin to delta-oriented variability modeling to generate delta views from delta domain models.
The NeoJoin queries in our application describe what delta domain model is used for the transformation, and how variability artifacts in the form of deltas are projected into the generated delta view.
Applied to the BCS running example (Figure~\ref{fig:example_delta}), a developer can define a NeoJoin query to project the deltas of the statemachine delta domain into a delta view.
For the running example, we assume the transformation does not change the structure of deltas or delta operations in the delta view, meaning deltas in the statemachine delta domain model are identical to their projections in the delta view.

\paragraph{\fbox{2} NeoJoin View Transformation}
After a query is defined, the NeoJoin transformation engine transforms the selected delta domain model to a view.
For the BCS running example (Figure~\ref{fig:example_delta}) with the previously described query, NeoJoin creates a delta view for the statemachine delta domain model.
Since no structural differences between the delta view and statemachine delta domain model exist, the transformation can directly copy all deltas and delta operations contained in the statemachine delta domain model.

\newpage

\paragraph{\fbox{3} Tool-assisted Modifications}
To start the change internalization steps, the developer applies and commits changes to the generated delta view.
The delta view can be edited automatically by tools, or manually by a developer.
Developers can use development environments like model editors and other external tools, as long as the structure of the underlying delta view is not changed.
The developer for the BCS running example adds the new statemachine delta (Figure~\ref{fig:example_hodelta}) in the delta view by using a statemachine delta editor, which was designed to be used on statemachine delta domain models directly.
The editor is compatible with the delta view, because the generated delta view is just a copy of the statemachine delta domain model.

\subsection{Change Internalization with the Var-V-SUM}\label{ch:process_real:sec:internalize}
\paragraph{\fbox{4} State-based Comparison}
The two common approaches to generate changes between two versions of an artifact are a state-based comparison or a change recording mechanism.
Since we can not guarantee tools used by the developer to edit the delta view have the capabilities to record changes, a state-based comparison is the more generally applicable approach.
By performing a state-based comparison between the delta view before and after the modifications, a higher-order view delta is created.
Each change performed by the developer is represented by a higher-order delta operation in this higher-order view delta.
To ensure the higher-order view delta is applicable, higher-order delta operations with containment dependencies must be generated in the correct order.
For the BCS running example, this means the delta view with the new statemachine delta (Figure~\ref{fig:example_hodelta}) is compared to the delta view without the new statemachine delta.
The resulting higher-order view delta includes the higher-order delta operations for the creation of the statemachine delta and the addition of delta operations for the new transition.
The higher-order delta operations for the statemachine delta creation must be applied before applying higher-order delta operations for the addition of delta operations into that statemachine delta.

\paragraph{\fbox{5} Model-to-Model Transformation}
This step can be realized with any kind of model-to-model transformation engine.
A non-exhaustive list of such possible transformation engines is provided by the survey of Kahani et al.~\cite{kahani_survey_2019}.
In order to perform the transformation, a mapping from deltas and delta operations in the delta view to deltas and delta operations in the delta domain model is required.
This mapping represents the opposite mapping to the one defined in the NeoJoin query earlier in the development process.
However, directly applying the mapping from the delta view to the delta domain model is not possible, since the deltas and delta operations in the view are present as change parameters of higher-order delta operations in the higher-order view delta.
So instead, the mapping has to be applied to the parameters of the higher-order delta operations that add/remove/modify these deltas and delta operations.
Identical to the last step, higher-order delta operations with containment dependencies must be placed in the correct order to ensure every higher-order delta operation in the higher-order propagation delta is applicable.
In the BCS running example, we assumed no structural change between the statemachine delta domain model and delta view exists.
An additional model-to-model transformation just copies the existing higher-order deltas and higher-order delta operations from the higher-order view delta to the higher-order propagation delta.

\paragraph{\fbox{6} Finding the Change Location}
The higher-order delta operations in the higher-order propagation delta must be applied to the delta domain model that was selected in the first process step.
The selection decision is located in the NeoJoin query, a NeoJoin-specific artifact.
To determine the correct delta domain model without dependencies on NeoJoin artifacts, all delta domain models can be searched for the delta repository, delta, or delta operation affected by the first higher-order delta operation in the higher-order propagation delta. 
After locating the correct delta domain model, the developer applies the higher-order propagation delta to it.
This application triggers Delta-CPRs that propagate changes into the other delta domain models.
For the BCS running example, the first operation in the higher-order propagation delta is the addition of a delta to the statemachine delta repository (Figure~\ref{fig:example_hodelta}), since all other higher-order delta operations depend on the existence of that delta.
Without examining the NeoJoin query, the developer can apply the higher-order propagation delta to the statemachine delta domain model.
Delta-CPRs trigger and add a new delta to the component domain.
This new component delta adds the input and output port, as depicted in Figure~\ref{fig:example_hodelta}.

\subsection{Technical Summary}\label{ch:process_real:sec:summary}
We employ NeoJoin as a state-of-the-art view generation tool to select the delta domain and generate the delta views.
The NeoJoin query must be manually defined once per delta domain, and can then be reused to automatically generate delta views of the selected domain.
After the view generation, the developer modifies the delta view with tool support.
The change internalization is realized via a state-based comparison of the delta view and a model-to-model transformation from the higher-order view delta to the higher-order propagation delta.
While the state-based comparison of the delta view can be performed automatically, the model-to-model transformation has to be defined manually once, but can then be reused as long as the NeoJoin query for the selected domain stays the same.
The search for the correct application delta domain model is realized by searching for the delta model element that is affected by the first higher-order delta operation in the higher-order propagation delta.
This search can be performed automatically, without intervention from the developer.
If a developer applies changes to a delta domain model, for which a NeoJoin query and model-to-model transformation already exist, the only development process step that requires some degree of developer effort is the change application to a delta view. All remaining development process steps can be automatically performed by tools.
\section{Evaluation}\label{ch:evaluation}
We evaluate the soundness of our change internalization approach and the time spent on the execution of change internalization steps \fbox{4} - \fbox{6}, when applied to the BCS case study.
The view generation steps are not evaluated because they are realized with NeoJoin.
NeoJoin was already extensively evaluated in previous work~\cite{koniglars_language_2026} and does not require an additional evaluation in this context.
The evaluation aims to determine how feasible the usage of our proposed development process is by evaluating the feasibility of the change internalization steps.
All artifacts to reproduce the evaluation can be found in a replication package~\cite{replication_package_views}.

\subsection{Research Questions}\label{ch:evaluation:sec:questions}
To determine how feasible the usage of our proposed change internalization steps is, we focus on two research questions:
\begin{itemize}
    \item \textbf{RQ1 Soundness: Can we correctly internalize changes on a delta view back into the Var-V-SUM domain, while preserving consistency between the delta domain models?}
    The change internalization is required to internalize the exact changes performed on the delta view by a developer, and to ensure consistency is preserved between all delta domain models at the same time.
    To answer this research question, we iteratively apply changes to a delta domain model in a Var-V-SUM, once via the change internalization steps, and once via direct change application to a delta domain model in the Var-V-SUM.
    The comparison of the resulting delta domain models provides information about the correctness of the approach.
    \item \textbf{RQ2 Runtime: How does the runtime of the proposed change internalization steps compare to direct change application on delta domain models?}
    View usage allows platform-oriented development, but is not feasible if the resulting overhead in runtime does not scale well with the model sizes.
    To answer this research question, we measure the runtimes for the higher-order view delta creation, the higher-order propagation delta creation, and the higher-order propagation delta application.
    We compare the additional steps of higher-order view delta and higher-order propagation delta creation to the application of the higher-order propagation delta to the delta domain model.
    Since a higher-order delta application is the minimal procedure necessary to apply changes to a delta domain model, the generation of the higher-order view delta and higher-order propagation delta represents the added runtime overhead of the change internalization steps.
\end{itemize}

\subsection{Subject System}\label{ch:evaluation:sec:subject-system}
\begin{figure}
\centering
\includegraphics[width=0.7\linewidth]{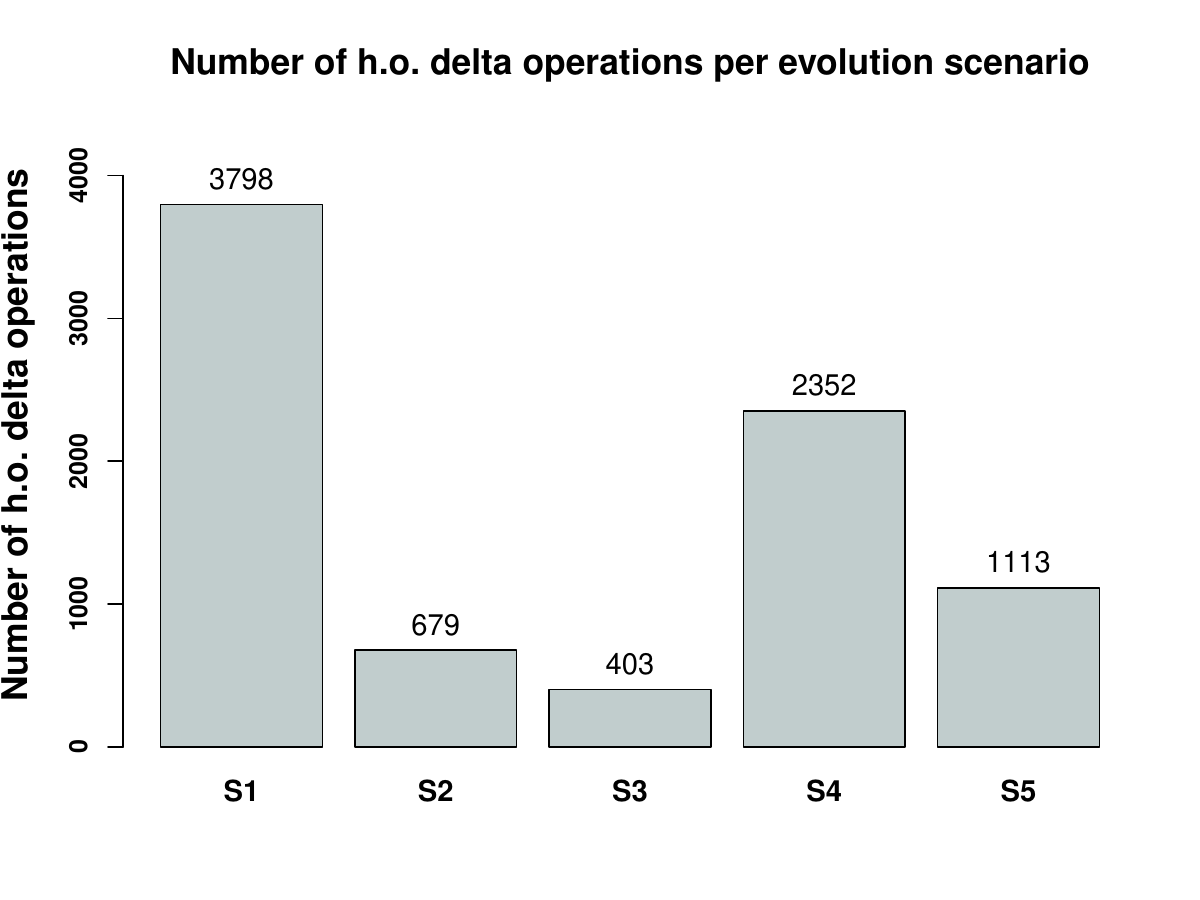}
\caption{The five BCS evolution scenarios with the number of contained higher-order delta operations.}\label{fig:numHoDeltas}
\end{figure}

\begin{figure}
\centering
\includegraphics[width=0.7\linewidth]{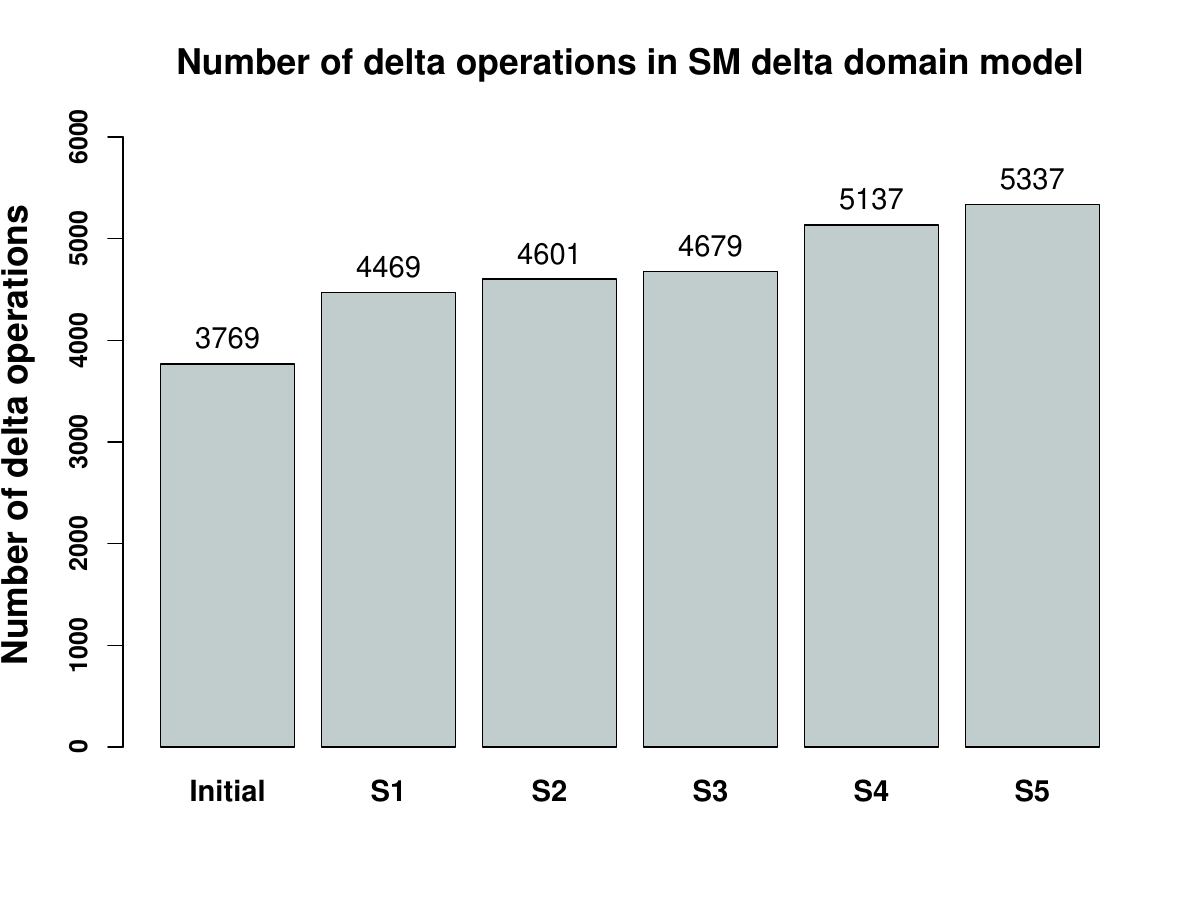}
\caption{The total number of delta operations contained in the statemachine delta domain model initially and after each evolution scenario is iteratively applied.}\label{fig:numTotalDeltas}
\end{figure}

We conduct our experiments with the multi-domain delta-based BCS case study by Lity et al.~\cite{lityDeltaorientedSoftwareProduct2017}, and evolution scenarios for the statemachine delta domain of the BCS introduced by Nahrendorf et al.~\cite{nahrendorf_applying_2018}.
By applying deltas without considering BCS evolution scenarios, 11616 valid configurations are derivable.
The evolution scenarios are composed of around 8400 higher-order delta operations, separated into five evolution scenarios.
Figure~\ref{fig:numHoDeltas} plots these five scenarios \texttt{S1} to \texttt{S5}, with the number of included higher-order delta operations per evolution scenario.
This number represents the number of changes that are applied to the statemachine delta domain model for the application of the evolution scenario.
Most of these changes are additions of delta operations to the statemachine delta domain model.
Figure~\ref{fig:numTotalDeltas} plots the number of total delta operations initially contained in the statemachine delta domain model and compares them to the number of total delta operations after the iterative application of each evolution scenario. 

The evolution scenarios add ECU statemachine behavior for a new wiper system (\texttt{S1}), LEDs for visual feedback on the wiper system (\texttt{S2}), heatable windows for the winter (\texttt{S3}), headlights with automatic light adjustments (\texttt{S4}), and adjustable seats for increased driver comfort (\texttt{S5}).
Some of the scenarios have prerequisites, e.g., the wiper LED evolution scenario \texttt{S2} requires the wiper system scenario \texttt{S1} to be applied already.
To ensure all evolution scenarios are applicable, we apply them iteratively in the order \texttt{S1}, \texttt{S2}, \texttt{S3}, \texttt{S4}, \texttt{S5}.
After iteratively applying the BCS evolution scenarios, 62258688 valid configurations are derivable.
To preserve consistency in the Var-V-SUM and propagate changes to the component delta domain model, we use the cross-domain Delta-CPRs between the BCS delta domains introduced by Bothe et al.~\cite{bothe_lifting_2026}.
All runtime measurements are performed on a single core of an Intel Core Ultra 7 258V with 32GB 8533MT/s RAM used as memory.

\begin{figure}
\centering
\includegraphics[width=0.6\linewidth]{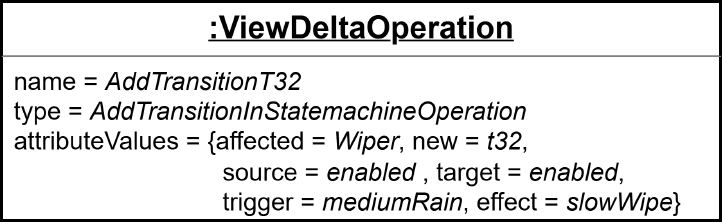}
\caption{An example delta operation in a delta view for the BCS statemachine delta domain model. The operation is not typed and includes a type attribute and attributeValues, which hold all values for attributes of that operation type.}\label{fig:viewop}
\end{figure}
\begin{figure}
\centering
\includegraphics[width=0.6\linewidth]{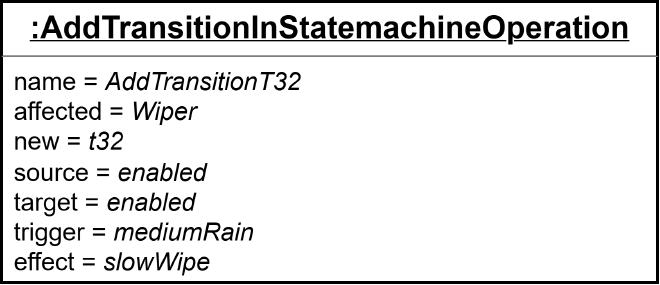}
\caption{An example delta operation in the BCS statemachine delta domain model. The operation is typed and contains all attributes needed to apply the operation to the statemachine delta domain model.}\label{fig:dialectop}
\end{figure}
To evaluate the change internalization, we use the technical realization of the development process described in Section~\ref{ch:process_real}, with one adjustment.
For the view structure in this development process realization, we choose a generic structure with explicit type attributes as depicted in Figure~\ref{fig:viewop}.
The depicted delta operation represents the transition delta operation inside the delta view that was added by the higher-order delta in Figure~\ref{fig:example_hodelta}.
This generic structure allows for reuse of our evaluation implementation for different delta dialects, to facilitate evaluations of the development process for more case studies, and to make them comparable.
The higher-order view delta can not be applied to the statemachine delta domain model, because the generic delta view structure does not match the delta dialect structure.
Figure~\ref{fig:dialectop} shows the applicable delta dialect representation for the transition delta operation example.
Development process step \fbox{5} in our evaluation is required to transform higher-order view deltas, that add delta operations as depicted in Figure~\ref{fig:viewop}, to higher-order propagation operations, that add delta operations as depicted in Figure~\ref{fig:dialectop}.

\subsection{Experiment Setup and Procedure}\label{ch:evaluation:sec:procedure}
We run an experiment to answer RQ1, and measure the runtime for parts of this experiment to answer RQ2.
\paragraph{RQ1: Soundness}
To evaluate the soundness, we ensure the change internalization applies changes to the delta domain model as intended and consistency preservation is triggered for the applied changes.
We begin by generating a Var-V-SUM, which consists of a statemachine delta domain model and a component delta domain model.
The two delta domain models are consistent with each other and represent the BCS case study without any evolution.
For each of the five BCS evolution scenarios \texttt{S1} to \texttt{S5}, we iteratively apply the platform-oriented development process:
\begin{enumerate}
    \item We generate a delta view of the statemachine delta domain model in the Var-V-SUM and apply the current evolution scenario to the generated delta view.
    \item We internalize the changes on the delta view back into the statemachine delta domain model in the Var-V-SUM.
    This includes the calculation of delta view changes, the translation to a higher-order propagation delta, the higher-order propagation delta application, and the application of consequential changes to the component delta domain model by the Delta-CPRs.
    \item We check if consequential changes have been propagated to the component delta domain model located in the Var-V-SUM.
    If consequential changes were propagated, we know the internalization is aware of consistency preservation and triggered the Delta-CPRs.
    \newpage
    \item We compare the statemachine delta domain model in the Var-V-SUM against a ground truth model.
    The ground truth model is a pregenerated statemachine delta domain model, with the evolution scenarios up to the current one directly applied (e.g., for \texttt{S3}, the evolution scenarios \texttt{S1}, \texttt{S2}, and \texttt{S3} are directly applied).
    If both statemachine delta domain models are identical, we know the change internalization steps were successful and internalized the changes as intended.
\end{enumerate}
At the end of the experiment, all evolution scenario changes should be included in the Var-V-SUM statemachine delta domain model, and consequential changes should be propagated into the Var-V-SUM component delta domain model.

\paragraph{RQ2: Runtime}
We measure and calculate average runtimes of change internalization steps, to examine how the runtime of development process steps \fbox{4} and \fbox{5} compare to the development process step \fbox{6}.
All runtimes are measured with the Java Microbenchmark Harness~\cite{openjdk}.
We measure the runtimes of a development step 40 times and calculate the average.
Before we measure runtimes for a change internalization step, we execute it 20 times to prepare caching structures.
Average development process step runtimes are calculated for each of the iteratively applied evolution scenarios \texttt{S1} to \texttt{S5}.
For each evolution scenario, we measure average runtimes for the following steps:
\begin{enumerate}
    \item The higher-order view delta generation via state-based comparison.
    \item The higher-order propagation delta generation via model-to-model transformation.
    \item Application of the higher-order delta to the statemachine delta domain model and application of consequential changes to the component delta domain model.
\end{enumerate}
We calculate the three average runtimes for each of the five evolution scenarios, resulting in 15 average runtimes in total.

\subsection{Results}\label{ch:evaluation:sec:results}
\paragraph{RQ1: Soundness}
The application of the change internalization steps for all five evolution scenarios \texttt{S1} to \texttt{S5} results in a statemachine delta domain model identical to the ground truth model.
The compared models share the same deltas, with the same delta operations and the same attributes per delta operation.
After the higher-order propagation delta of each evolution scenario is applied to the statemachine delta domain model, consequential changes are propagated to the component delta domain model in the Var-V-SUM.
Because the changes applied to the statemachine delta domain model are identical to the ground truth model with directly applied evolution scenarios, the consequential changes propagated to the component delta domain model are also identical for direct application and our change internalization approach.

\begin{figure}
\centering
\includegraphics[width=0.8\linewidth]{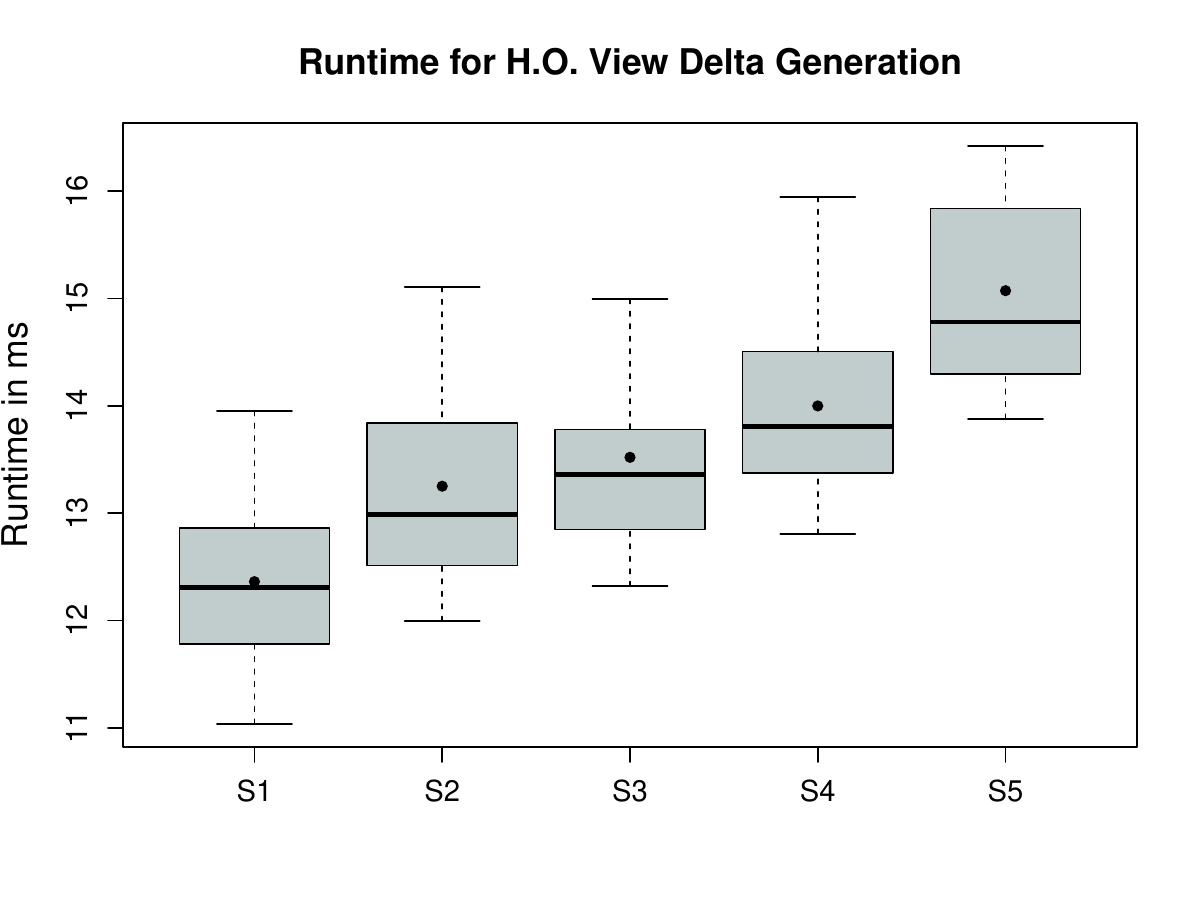}
\caption{The runtime measurements for the generation of the higher-order view delta in the development process step \fbox{4}. The black dots indicate the average runtimes from Table~\ref{tbl:comparisons}.}\label{fig:genViewDelta}
\end{figure}

\begin{figure}
\centering
\includegraphics[width=0.8\linewidth]{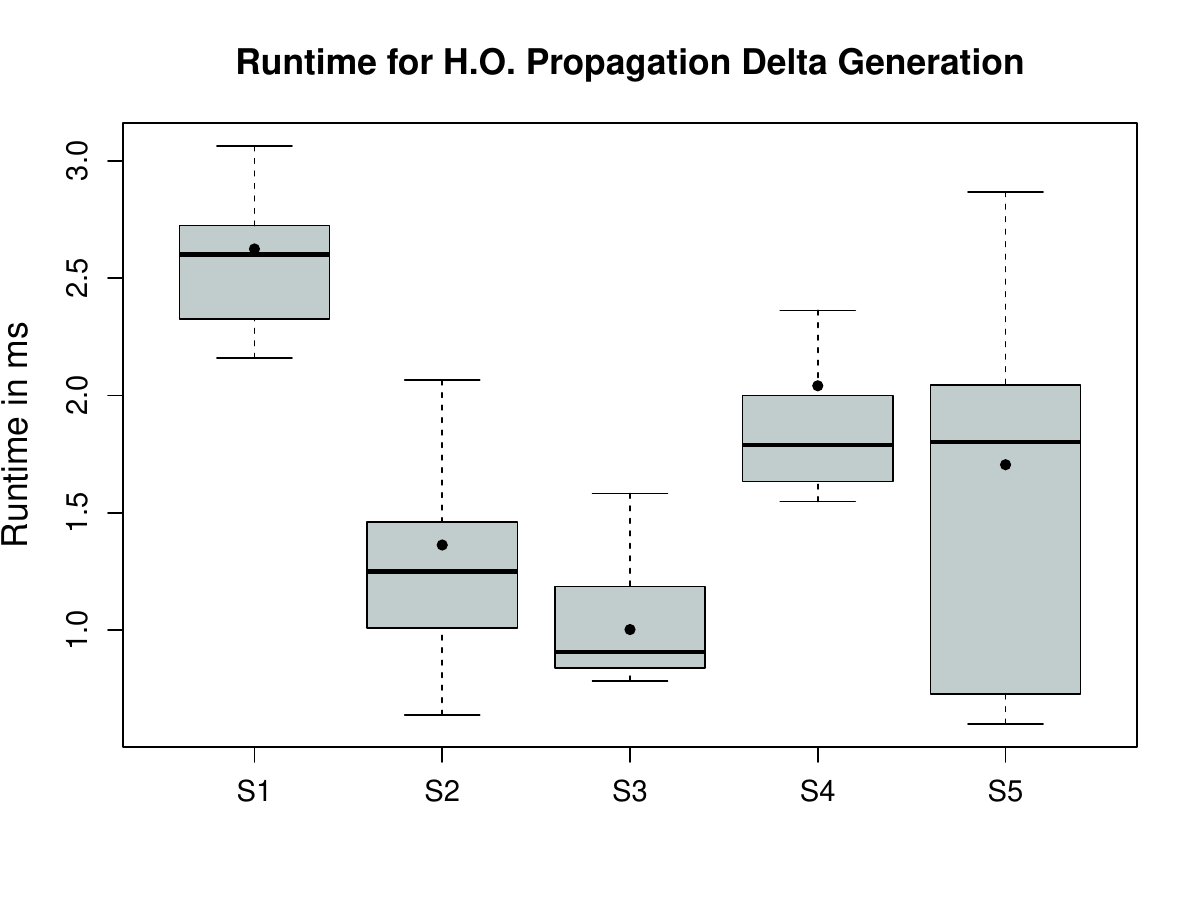}
\caption{The runtime measurements for the generation of the higher-order propagation delta in the development process step \fbox{5}. The black dots indicate the average runtimes from Table~\ref{tbl:comparisons}.}\label{fig:genPropDelta}
\end{figure}

\begin{figure}
\centering
\includegraphics[width=0.8\linewidth]{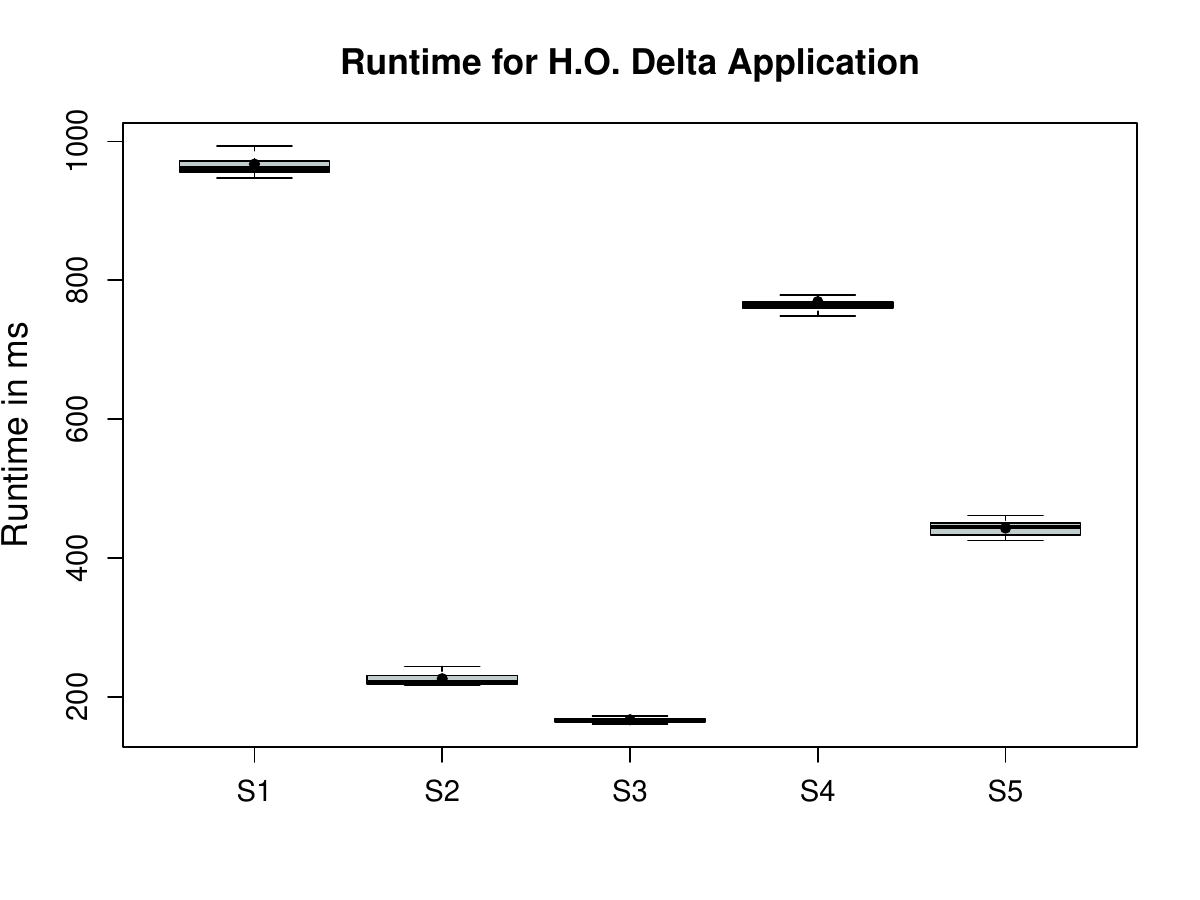}
\caption{The runtime measurements for the application of the higher-order delta in the development process step \fbox{6}. The black dots indicate the average runtimes from Table~\ref{tbl:comparisons}.}\label{fig:applyDelta}
\end{figure}

\paragraph{RQ2: Runtime}
Runtime measurement results are depicted as box plots in Figure~\ref{fig:genViewDelta}, Figure~\ref{fig:genPropDelta}, and Figure~\ref{fig:applyDelta}, for the execution of development process step \fbox{4}, \fbox{5}, and \fbox{6} respectively.
The average runtimes of development process steps for each evolution scenario are shown in Table~\ref{tbl:comparisons}, and marked in the corresponding box plots.
Average runtimes for the generation of a higher-order view delta and the generation of a higher-order propagation delta are significantly smaller than the average runtime of the higher-order delta application by orders of magnitude.
The average runtime per generation of the higher-order view delta in a scenario grows monotonously from \texttt{S1} to \texttt{S5} (see Figure~\ref{fig:genViewDelta}).
For the other development process steps, the order from longest average runtime to shortest is \texttt{S1}, \texttt{S4}, \texttt{S5}, \texttt{S2}, and \texttt{S3} (see Figure~\ref{fig:genPropDelta} and Figure~\ref{fig:applyDelta}).
\begin{table}[b]
\caption{Average runtimes for the three change internalization steps (\fbox{4}, \fbox{5}, and \fbox{6}) of evolution scenario \texttt{S1} to \texttt{S5}.}\label{tbl:comparisons}
\begin{tabular}{|l|c|c|c|c|c|}
\hline
Dev. Process Step & Avg. Time S1 & Avg. Time S2 & Avg. Time S3 & Avg. Time S4 & Avg. Time S5 \\
\hline
 \fbox{4} Gen. H.O. View Delta            & 12,36 ms   & 13,25 ms & 13,52 ms  & 14 ms     & 15,07 ms    \\
\hline
 \fbox{5} Gen. H.O. Propa. Delta     & 2,62 ms   & 1,36 ms   & 1 ms      & 2,04 ms   & 1,70 ms     \\
\hline
\fbox{6} H.O. Delta Application                 & 967,17 ms & 226,44 ms & 167,44 ms & 769,23 ms & 443,24 ms   \\
\hline
\end{tabular}
\end{table}

\subsection{Discussion}\label{ch:evaluation:sec:discussion}
\paragraph{RQ1: Soundness}
We answer RQ1 positively.
The results of the experiment show that our proposed development process correctly internalizes changes from delta views into delta domain models contained inside a Var-V-SUM, and triggers consistency preservation accordingly.
The developer can propagate all changes to a delta domain model of a Var-V-SUM that have been applied to a delta view.
Together with the existing NeoJoin view generation, this enables consistency-aware platform-oriented development in a Var-V-SUM via delta views.

\paragraph{RQ2: Runtime}
We show that the change internalization steps take almost the same amount of time as directly applying changes to a delta domain model.
The average runtimes for the application of a higher-order delta heavily outweigh the average runtimes for the generation of the higher-order view delta and higher-order propagation delta by orders of magnitude (see Table~\ref{tbl:comparisons}).
The generation of the higher-order view delta and higher-order propagation delta is the additional step added when internalizing changes with the proposed development process, since the application of a higher-order delta to the delta domain model is the minimal requirement for change application.

When comparing the runtimes in Figure~\ref{fig:genViewDelta}, Figure~\ref{fig:genPropDelta}, and Figure~\ref{fig:applyDelta}, to the number of higher-order delta operations in Figure~\ref{fig:numHoDeltas} and delta operation additions in Figure~\ref{fig:numTotalDeltas}, we can determine which of these two parameters has a significant influence on the runtimes of change internalization steps.
The average runtime for the calculation of the higher-order view delta shows that the runtime of this development process step corresponds to the number of delta operations in the statemachine delta domain model (compare Figure~\ref{fig:genViewDelta} to Figure~\ref{fig:numTotalDeltas}).
After the addition of new delta operations to the statemachine delta domain model and the generation of a delta view, the calculation of the next higher-order view delta takes longer, independent of the changes the developer applied to the delta view.
This is expected for a state-based comparison, since every delta operation in the statemachine delta domain model is projected into the delta view and must be checked for changes.
We discuss future research to reduce the number of elements in the delta views and therefore the runtime of development process step \fbox{4} in Section~\ref{ch:extensions:sec:filter}.
The remaining runtime averages show that the runtimes of the last two development process steps correspond to the number of delta operations in the higher-order view delta and therefore the number of changes in the evolution scenario (compare Figure~\ref{fig:genPropDelta} and Figure~\ref{fig:applyDelta} to Figure~\ref{fig:numTotalDeltas}).
This is also expected, since the number of evolution scenario changes directly corresponds with the size of higher-order propagation deltas and the number of changes that have to be applied to a delta domain model.
\subsection{Threats to Validity}\label{ch:threats}
\paragraph{Internal Validity}\label{ch:threats:sec:internal}
Taking meaningful runtime measurements in Java is known to be difficult, because of all the performance ambiguities connected to the usage of a virtual machine and garbage collection~\cite{georges_statistically_2007}.
However, standard runtime measurement libraries exist that control ambiguities in runtime-affecting parameters as best as possible.
We use such a library in JMH~\cite{openjdk} for our runtime measurements and perform all our measurement iterations 20 times to ensure we measure meaningful average runtimes.
In our evaluation implementation, we follow all the best practices for using JMH, such as warm-up iterations to prepare caching structures and ensuring the compiler does not remove code under evaluation as part of optimizations.

\paragraph{External Validity}\label{ch:threats:sec:external}
The BCS case study is limited in both size and number of delta domains~\cite{lityDeltaorientedSoftwareProduct2017}.
Without evolution scenarios, 11616 valid configurations are derivable with artifacts in two domains.
But the case study has already been widely applied to variability research, grows to over 62 million valid configurations with evolution scenarios, and represents one of the most extensive delta-based multi-domain system case studies available to researchers.
Because we currently only evaluate the change internalization for a delta view of a single domain, the evaluation is independent of the number of delta domains in the Var-V-SUM.

The BCS evolution scenarios by Nahrendorf et al.~\cite{nahrendorf_applying_2018} almost exclusively consist of additions and modifications of delta operations.
Removals of delta operations are underrepresented compared to additions and modifications.
This does not limit the significance of the evaluation results, because the removal of delta operations for the development of a delta-based variant-rich system is always optional.
Instead of removing a delta operation, we can add a second delta operation that is applied after the first one and reverts the change performed by the first delta operation.
\section{Development Process Extensions}\label{ch:extensions}
The proposed development process enables platform-oriented development of multi-domain variant-rich systems, but sets restrictions on the generated views.
These two restrictions are the single-domain nature of the generated views, and the fact that generated views always include the full variant space of a selected domain.
We discuss possible extensions to the development process to address these restrictions, and explain problems that arise when applying the extensions.
To manage what parts of the variant space are projected into the views, we discuss the addition of filter criteria to the view generation in Section~\ref{ch:extensions:sec:filter}.
To support multi-domain views, we discuss the necessary adjustments to the development process steps in Section~\ref{ch:extensions:sec:multi}.
Both extensions are not fully compatible and applicable with our development process yet, but provide a suitable starting point for future research.

\subsection{Partial Variant Space Delta Views}\label{ch:extensions:sec:filter}
\begin{figure}[ht]
\centering
\includegraphics[width=\linewidth]{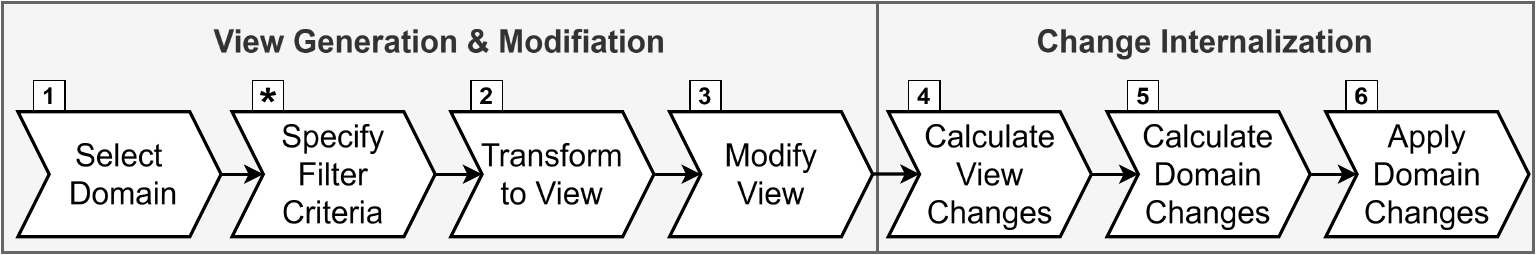}
\caption{A visualization of the extended development process. The \texttt{View Generation \& Modification} is extended by a new \texttt{Specify Filter Criteria} step.}\label{fig:process_filter}
\end{figure}
From the runtime evaluation in Section~\ref{ch:evaluation}, we conclude that the generation of the higher-order view delta scales with the number of delta operations in the delta view.
With a growing number of delta operations in the delta domain models, projecting all delta operations produces delta views with increasing size.
This not only increases the runtime of the higher-order view delta generation, but also increases complexity for developers, because searching and understanding relevant existing deltas for evolution becomes increasingly harder.
To address these issues, we suggest a filter extension to the view generation steps, to project only a subset of the variant space into the delta view.
The development process with the new filter extension is depicted in Figure~\ref{fig:process_filter}.
The newly added filter criteria specification \fbox{*} allows specifying what variability artifacts should be projected into the delta view, and which ones should be omitted for the view generation.

To realize this step for a Var-V-SUM, the NeoJoin parameter extension by Eger et al.~\cite{eger_consistent_2026} gets applied.
This extension allows a developer to provide additional information to a NeoJoin view transformation.
The developer can make use of this extension by providing a filter to the transformation, which is used to filter for deltas and delta operations that should be projected into the delta view.
A resulting delta view only consists of a subset of deltas and delta operations, compared to the delta domain model it was generated from.

\newpage

Applying the development process extension to a variant-rich system requires additional restrictions and careful consideration of filter criteria.
Because the filtered delta view represents a variant space subset, issues related to derivability of system variants can arise~\cite{westphalDerivingSubsetSoftware2020}~\cite{linsbauerDerivationSubsetProduct2022}.
Further research is required to determine what variant-rich systems require which restrictions for filter criteria, to avoid system variant derivability issues.

\subsection{Multi-Domain Delta Views}\label{ch:extensions:sec:multi}
The development process proposed in Section~\ref{ch:process} is designed to only create delta views for a single delta domain model at a time.
If a developer wants to apply changes to multiple delta domains, the current development process design requires them to apply the development process once to each delta domain model.
We suggest an adjustment to the development process steps to support delta views with deltas and delta operations from multiple delta domains.
The domain selection \fbox{1} is required to change to enable the selection of multiple domains for the view generation.
This allows the creation of multi-domain delta views, but the change internalization has to be adjusted to internalize the changes in the correct domains.
The higher-order propagation delta generation \fbox{5} has to result in one higher-order propagation delta per selected domain, and the higher-order propagation delta application \fbox{6} has to apply each higher-order propagation delta to its correct delta domain model.

To realize these adjustments to a Var-V-SUM, the NeoJoin view generation, the model-to-model transformation for the higher-order propagation delta, and the delta domain model search must be adjusted.
NeoJoin natively supports multi-domain views by merging models on semantic overlap.
By applying this functionality to delta domain models, NeoJoin can be used to create multi-domain delta views by merging semantic overlap of deltas and delta operations. 
Changes on multi-domain delta views can be expressed in a higher-order view delta, but not directly applied to the delta domain models since different parts of the changes have to be propagated into different delta domain models.
The model-to-model transformation for the generation of the higher-order propagation deltas has to be adjusted accordingly.
Instead of transforming one higher-order view delta to one higher-order propagation delta, it has to transform one higher-order view delta to multiple higher-order propagation deltas.
The search for the correct delta domain has to be performed once per higher-order propagation delta, to ensure all changes are propagated to the delta domain models.

However, this change propagation becomes problematic if changes are applied to semantically overlapping information between at least two delta domains.
Under the assumption that Delta-CPRs synchronize the semantic overlap, change duplicates can occur with this approach.
Changes to semantic overlap are applied once as consequential changes of a Delta-CPR execution, triggered by a higher-order propagation delta application to another delta domain model, and once via the application of the higher-order propagation delta to the delta domain model directly.
Possible solutions motivated by database technology are under research and not yet applied to the Var-V-SUM.
A promising solution is the employment of atomic transactions in Vitruvius~\cite{jutz_concurrent_2026}, ensuring changes are bundled together accordingly.
Another possible solution is allowing temporary inconsistencies~\cite{pandi_temporary_2005} between the application of the higher-order propagation deltas and only recovering consistency after all delta operations are applied.
The problem can also be solved by establishing conflict resolution behavior if duplicates occur.
This approach is implemented in database systems, such as the \texttt{ON CONFLICT} clause in PostgreSQL~\cite{postgresql}.
\section{Related Work}\label{ch:literature}
Platforms with variability artifacts as depicted in Figure~\ref{fig:platform} form the basis of our approach.
Platform-oriented development of variant-rich systems scales really well with the amount of system variants, but requires a high amount of up-front investment.
Mahmood et al.~~\cite{mahmood_seamless_2021}~\cite{mahmood_virtual_2024} introduce the \textit{virtual platform} to reduce up-front investment for the creation of a full platform and facilitate platform-oriented development for independently existing system variants.
To realize a platform, some kind of variability artifact is needed to derive multiple variants of the system.
Schaefer et al.~\cite{schaeferDeltaOrientedProgrammingSoftware2010} introduce delta-oriented variability modeling, which provides such variability artifacts in the form of deltas.

If a system consists of multiple domains, modeling this system requires more than one domain model.
Between these domain models, semantic overlap, among other possible dependencies, can occur.
If the semantic overlap is different between two domain models, the models become inconsistent.
Klare et al.~\cite{klare_enabling_2021} introduce the V-SUM in the Vitruvius approach to automatically manage inconsistencies by reacting to changes in one domain model with the generation and execution of changes in other domain models to preserve consistency.
This consistency preservation mechanism has synergies with delta-oriented variability modeling and therefore also with platform-oriented development.
Neumann et al.~\cite{neumann_evaluating_2026} show that the iterative nature of both approaches allows them to be combined.
The changes performed in the context of consistency preservation on a single system variant can be modeled as deltas and incorporated into a platform to support the development of a multi-domain platform.
However, the model evolution is performed on a single system variant.
Bothe et al.~\cite{bothe_lifting_2026} build on this idea by constructing a platform with integrated consistency preservation.
They construct the Var-V-SUM by using delta models as the domain models and employing the Vitruvius consistency preservation between these delta domain models.
This results in a multi-domain platform, which can guarantee consistency for derivable system variants.

To facilitate development on a V-SUM (and Var-V-SUM), Vitruvius employs view-based development.
Atkinson et al.~\cite{atkinson_orthographic_2010}~\cite{atkinson_fundamental_2015} introduce view generation, view management, and explore different realizations of view-based development.
These works form the foundations of the projective views supported by Vitruvius.
Walkingshaw and Ostermann~\cite{walkingshawProjectionalEditingVariational2014} describe how views can be used to develop individual system variants by extracting variability in variability artifacts.
They apply their ideas to variation annotations in source code (e.g. \texttt{\#ifdef}), but do not consider multi-domain systems, platform-oriented development, or consistency preservation.
Ananieva~\cite{ananievaConsistentViewBasedManagement2022} combines the modeling of variability in space (variants) and time (evolution) by applying delta-oriented variability modeling with view-based development.
However, the proposed views are intended for modifications to domain models via editing of system variants.
The view generation and change internalization for platform-oriented development is not considered.
The same applies to works of Schwägerl and Westfechtel~\cite{schwagerl_supermod_2016} and Hinterreiter et al.\cite{hinterreiter_featureoriented_2021}.
Both approaches and their tool implementations manage variability internally, but variability artifacts are not directly exposed to the developer via views.

Mukelabai et al.~\cite{mukelabai_multiview_2018} introduce \textit{PEoPL}, an approach to generate variability-aware views with support for platform-oriented development, but specifically tailor it to the usage of program code artifacts.
While some aspects are transferable to other model artifacts, a full application to delta-oriented variability modeling is not possible.
To generate platform-oriented development-compatible views, a view generation with more possibilities for customization is required.
König et al.~\cite{konig_dynamic_2025}~\cite{koniglars_language_2026} present NeoJoin, an approach to generate single-domain and multi-domain views of domain models in a V-SUM.
Eger et al.~\cite{eger_consistent_2026} were the first to present a vision for the application of NeoJoin to variability artifacts, but they focus on views that combine \textit{solution space variability artifacts} (e.g. deltas) with \textit{problem space variability artifacts} (e.g. feature models).
The examined inconsistencies in this context are therefore also between problem and solution space.
Our work is concerned with solution space variability artifacts in the form of delta domain models and additionally examines the change internalization from views back into these delta domain models to avoid solution space inconsistencies.

In our development process, the changes applied to these solution space variability artifacts are represented by higher-order propagation deltas.
After such a higher-order propagation delta is applied in our development process, consistency preservation triggers and propagates consequential changes to other delta domain models.
This means changes in the higher-order propagation delta have consequences for developers of other domains and should be communicated.
Ochs et al.~\cite{ochs_improving_2026} introduce \textit{abstract change descriptors}, a domain-independent way of describing changes to a system domain, which is also applicable to describe changes to system delta domains~\cite{schafermarvin_abstract_2026}.
The higher-order propagation delta produced by our platform-oriented development process can be used to generate such abstract change descriptors for the changes performed in the view modification step.
\section{Conclusion}\label{ch:conclusion}
We present a development process to facilitate platform-oriented development of variant-rich multi-domain systems by using views, without risking the loss of consistency between domain models.
The development process allows the projection of variability artifacts into views to enable the application of changes to multiple system variants simultaneously.
All changes performed on the views are then internalized back into the original variability-aware domain models.
We apply the development process to the Var-V-SUM~\cite{bothe_lifting_2026} with Vitruvius consistency preservation~\cite{klare_enabling_2021}.
The evaluation shows that the application of the proposed internalization steps has only a minimal runtime overhead compared to directly applying changes on delta domain models.

Existing view-based approaches for variant-rich multi-domain systems do not consider consistency preservation or only create projections of individual system variants and therefore only support changes on a single system variant.
Development on a single system variant is not sufficient for changes that affect a large number of system variants.
The proposed development process can be applied to variant-rich multi-domain systems, to allow the projection of variability artifacts into views coupled with consistency-aware change internalization back into variability artifacts of the domain models.
This allows developers to follow the platform-oriented development paradigm and perform changes to a large number of system variants, without introducing inconsistencies in these system variants.

A developer might want to combine contents of multiple delta domain models into a single delta view (see Section~\ref{ch:extensions:sec:multi}).
While the change internalization for delta views of a single domain is already fully functional with the current Var-V-SUM implementation, change internalization from delta views of multiple domains requires future research to avoid the potential propagation of duplicated changes.
The same applies to the filtering of the variant space in delta views as discussed in Section~\ref{ch:extensions:sec:filter}, where future research is required to ensure system variants remain derivable.
Combining both extensions to create filtered multi-domain delta views might also be possible, but requires research into both extensions.
Variant-rich systems are usually configured via a selection of features from a separate \textit{feature model}.
Evolving variant-rich systems usually involves coevolution of these feature models, but feature models are currently not considered in the delta views.
Eger et al.~\cite{eger_consistent_2026} demonstrate ideas of how to incorporate feature model information in a variability-aware view, but future research is required to incorporate these ideas into our development process.
In addition to these future research topics, we suggest surveys and field studies with domain experts of variant-rich multi-domain systems to help  understand further requirements for platform-oriented development of variant-rich multi-domain systems.
\newline
\newline
\noindent \textbf{Acknowledgment} \\
Funded by the Deutsche Forschungsgemeinschaft (DFG, German Research Foundation) – SFB 1608 – 501798263 and the KASTEL Security Research Labs.

\printbibliography

\end{document}